\documentclass[aps,prb,twocolumn,floatfix,english,showpacs,10pt,superscriptaddress]{revtex4-2}%
\usepackage{graphicx}
\usepackage{amsmath}
\usepackage{physics}
\usepackage{amssymb}
\usepackage{mathrsfs}
\usepackage{colordvi}
\usepackage{verbatim}
\usepackage{xcolor}
\usepackage{mathrsfs}
\usepackage{epsfig}
\usepackage{lipsum}
\usepackage{amsfonts}
\usepackage[unicode=true, breaklinks=false, pdfborder={0 0 1}, backref=false,
colorlinks=true, linkcolor=blue, urlcolor=blue, citecolor=blue]{hyperref}%
\providecommand{\U}[1]{\protect\rule{.1in}{.1in}}

\setcitestyle{numbers,square}
\begin{document}
\title{Self-Acceleration in Multiband Non-Hermitian Systems }

\author{Hongwei Yao}

\affiliation{Hunan Provincial Key Laboratory of Flexible Electronic Materials Genome Engineering,
School of Physics and Electronic Sciences, Changsha University of Science and Technology, Changsha 410114, P. R. China}

\author{Bowen Zeng}
\email[]{zengbowen@csust.edu.cn}
\affiliation{Hunan Provincial Key Laboratory of Flexible Electronic Materials Genome Engineering,
School of Physics and Electronic Sciences, Changsha University of Science and Technology, Changsha 410114, P. R. China}

\author{Kunling Zhou}
\email[]{009559@csust.edu.cn}
\affiliation{
School of Physics and Electronic Sciences, Changsha University of Science and Technology, Changsha 410114, P. R. China}

\author{Zhiqiang Fan}
\email[]{zqfan@csust.edu.cn}
\affiliation{Hunan Provincial Key Laboratory of Flexible Electronic Materials Genome Engineering,
School of Physics and Electronic Sciences, Changsha University of Science and Technology, Changsha 410114, P. R. China}

\makeatletter
\newcommand{\rmnum}[1]{\romannumeral #1}
\newcommand{\Rmnum}[1]{\expandafter\@slowromancap\romannumeral #1@}
\makeatother

\begin{abstract}
In single-band non-Hermitian lattices, the self-acceleration of a localized wave packet is generally proportional to the signed area enclosed by the complex-energy spectrum, providing a dynamical connection to the non-Hermitian skin effect (NHSE). Here, we extend this relation to multiband systems by deriving a general analytical formula that separates intraband and interband contributions. We show that the spectral-area relation generally breaks down in multiband systems, where the acceleration depends on the initial-state preparation, eigenstate structure, and interband interference. In particular, different initial excitations can produce opposite accelerations under the same spectrum. The conventional single-band relation is recovered in the fully decoupled limit. Furthermore, we demonstrate that a synthetic magnetic flux provides an additional means of controlling the magnitude and direction of self-acceleration. Our results reveal the essential role of internal degrees of freedom in multiband non-Hermitian dynamics.
\end{abstract}
\maketitle

\textit{Introduction.}---The non-Hermitian skin effect (NHSE) represents one of the most distinctive phenomena in non-Hermitian systems, where an extensive number of bulk eigenstates accumulate at the boundaries under open boundary conditions~\cite{lee2016anomalous,xiong2018,kunst2018biorthogonal,yao2018edge,yokomizo2019non,yang2020non,ashida2020non,borgnia2020non,okuma2020,zhang2020,bergholtz2021exceptional,zhang2022review,ding2022non,zhang2022universal,yu2024non,PhysRevX.8.031079,PhysRevLett.134.176601}. Beyond the distinctive wavefunction distribution, the NHSE also gives rise to a wealth of anomalous dynamical behaviors that have no Hermitian counterparts such as  non-Hermitian edge burst~\cite{wang2021quantum,xue2022non,xiao2024observation,zhu2024observation,xndz-x1w5}, non-hermitian abnormal frequency response~\cite{xue2025non,yang2025real,PhysRevB.110.L140302,liu2026finite} and quantum sensing enhancement~\cite{lau2018fundamental,mcdonald2020exponentially,budich2020non,koch2022quantum}. These phenomena reveal the rich physical consequences of the NHSE in different contexts, yet a more fundamental issue concerns the dynamical origin of the NHSE itself: how a bulk excitation, initially localized in the bulk with zero mean momentum, evolves toward the skin-localized states.


This issue is closely related to the self-acceleration of a wave packet in non-Hermitian systems, whereby a bulk-localized excitation spontaneously accelerates in one direction. Such self-acceleration has attracted particular attention as an early-time dynamical signature of the NHSE~\cite{longhi2022non}. The resulting directional acceleration later crosses over to a persistent flow that builds up the open-boundary skin states~\cite{zhang2020}, offering an experimentally accessible signature of the NHSE~\cite{weidemann2020topological}. Recent studies have established that in single-band non-Hermitian lattices, the initial acceleration of a localized wave packet is proportional to the area enclosed by the complex energy spectrum under periodic boundary condition (PBC)~\cite{longhi2022non}. This geometric relation has been verified across various single-band models and has been instrumental in understanding the interplay between non-Hermitian topology and dynamical responses~\cite{he2026anomalous}. In two-dimensional single-band lattice, a similar correspondence has been experimentally demonstrated in lossy photonic quantum walks, where the self-acceleration is proportional to the volume enclosed by the eigenspectrum in the complex parameter space~\cite{xue2024self}. While studies on two-band non-Hermitian lattices have revealed that the self-acceleration becomes sensitive to the initial excitation distribution across the two sublattices~\cite{longhi2022non,xue2024self}, indicating that the simple single-band geometric description may no longer suffice in multiband settings. Nevertheless, the underlying mechanism responsible for this breakdown and the role of initial-state preparation in multiband self-acceleration remain to be fully understood.



In this work, we address this question by studying the self-acceleration in multiband non-Hermitian lattices. By deriving a general analytical formula for the short-time center-of-mass dynamics, we disentangle the intraband and interband contributions and demonstrate that the conventional correspondence between self-acceleration and complex spectral area does not generally survive in multiband systems. The breakdown arises from the momentum-dependent eigenstate structure and interband interference which have no single-band counterpart, making the acceleration sensitive to the preparation of the initial excitation; even when the PBC spectra enclose identical areas, different initial preparations can produce drastically different—and even qualitatively opposite—acceleration responses. In the fully decoupled limit, the interband contribution vanishes identically, while the intraband response recovers the weighted single-band spectral-area contributions, thereby recovering the known single-band relation as a special case. Furthermore, we demonstrate that introducing a synthetic magnetic flux via Peierls phases~\cite{lin2025manipulating,wu2022flux,PhysRevA.102.032610,han2025observation,atala2014observation,orignac2001meissner} offers a practical means to continuously tune the self-acceleration, providing an experimentally accessible control knob. Our findings establish that the single-band geometric description is fundamentally insufficient for multiband systems, and reveal additional opportunities for controlling directional wave-packet dynamics in multiband non-Hermitian lattices~\cite{longhi2022non,xue2024self,lin2025manipulating,xue2022non,xiao2024observation,zhu2024observation,li2024observation,li2022dynamic,48wx-5gmj}.

\begin{figure}
    \centering
    \includegraphics[width = 0.35\textwidth]{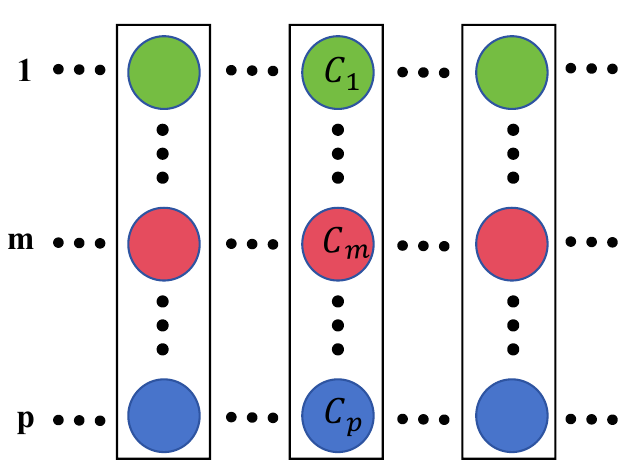}
    \caption{Schematic of the multiband lattice model. Different colors distinguish the sublattices, and each dashed box encloses a single unit cell. The initial excitation amplitude on the $m$-th sublattice site is denoted by $C_m$.}
    \label{fig-model}
\end{figure}

\section{Self-Acceleration in Multiband Lattices} We start with a general multiband non-Hermitian lattice, as shown in Fig.~\ref{fig-model}. In such a lattice, each unit cell consists of $p$ different sublattices,  which are distinguished by different colors. Consequently, the system hosts $p$ bands, and the momentum-space Hamiltonian can generally be expressed as   a $p\times p$ matrix, 
\begin{equation}
    H(k)=\sum_{r=-R}^{R} T(r)e^{ikr} .
\end{equation}
Here, $T(r)$ is the hopping matrix and $R$  represent the hopping ranges. Because of the non-Hermiticity of the Hamiltonian, the eigenvectors of such a system obey the biorthogonal relation~\cite{ashida2020non,brody2014biorthogonal}. The right and left eigenvectors for the eigenenergy $E_s(k)$ associated with the $s$-th band are defined as $H(k) \ket{u_s^R(k)}=E_s(k)\ket{u_s^R(k)}$ and $\bra{u_s^L(k)}H(k)=E_s^{\ast}(k)\bra{u_s^L(k)}$, and take the form 
\begin{align} 
    &\ket{u_s^R(k)} =
\big(
A_{s}^1(k) ,
A_{s}^2(k) ,
\cdots,
A_{s}^p(k)
\big)^{T}, \\
&\bra{u_s^L(k)} = \big( F_{s}^1(k), F_{s}^2(k), \cdots, F_{s}^p(k) \big).
\end{align}
Here, superscript in $A_{s}^m(k)$ and $F_{s}^m(k)$ denotes the projections of the right and left eigenstates on the $m$-th sublattice, respectively. The biorthogonal relation renders that $\bra{u_s^L(k)}\ket{u_s^R(k)}=\delta_{kk'}\delta_{ss'}$~\cite{ashida2020non,brody2014biorthogonal}.

In contrast to the single-band case  where a single-site excitation is described by a single scalar amplitude, the initial wavepacket in the multiband case is generally a vector with nonzero components on different sublattices.
\begin{equation}
    |\Phi_0\rangle =
\big(C_1,C_2 \dots,C_p \big)^T,
\end{equation}
where $C_m$ is the initial excitation amplitude on the $m$-th sublattice, as shown in Fig.~\ref{fig-model}. 
For simplicity, we assume that the initial excitation is normalized, satisfying $|\langle\Psi_0|\Psi_0\rangle|^2=1$. This set of coefficients constitutes an additional degree of freedom and allows for various excitation patterns. These excitations generally have different projections onto the eigenvectors $\ket{u_s^L(k)}$ belonging to different bands $E_s(k)$ which directly influence the  early-time dynamics of system. This can be seen as follows. 

The time-evolved wave function $\psi_m(n,t)$ exactly describes the evolution of the wave packet at site \(n\) on the \(m\)-th sublattice. For an infinitely long lattice, by solving the Schrödinger equation in momentum space, it can be expressed as a superposition over all bands,
\begin{align}
\label{eq-position-wave}
&\psi_m(n,t) =\int_{-\pi}^{\pi} \frac{dk}{2 \pi} \, \phi_m(k,t) \, e^{ikn} \,  ,\\
&\phi_m(k,t) = \sum_{s} M_s^m(k) e^{-iE_s(k)t} .
\label{eq:psi}
\end{align}
Here, $\psi_m(k,t)$ denotes the wave functions in momentum space and the coefficient \(M^{m}_{s}(k)\) represents the projection of the initial state onto the \(s\)-th band and the \(m\)-th sublattice,
\begin{equation}
M_{s}^m(k) = A_{s}^m(k) \sum_{l=1}^p C_{l} \, F_{s}^l(k).
\label{eq:Mdef}
\end{equation}
Using the completeness relation, we have the useful identity, \(\sum_{s=1}^p M_s^m(k) = C_m\). Equation~\eqref{eq:Mdef} shows that this projection is directly determined by the initial excitation and influences the time evolution of the wave packet, in contrast to the single-band case. This provides a way to manipulate the dynamics of the system~\cite{longhi2022non,xue2024self}.

The center-of-mass (COM) position of the total wave packet is defined by summing the probabilities over all sublattices~\cite{longhi2022non},
\begin{equation}
n(t) = \frac{\displaystyle \sum_{n} \sum_{m=1}^p n \, |\psi_{n}^m(t)|^2 }
{\displaystyle \sum_{n} \sum_{m=1}^{p}|\psi_{n}^m(t)|^2 }.
\label{eq:COM}
\end{equation}
Taking the Eq.~\eqref{eq-position-wave}, the denominator of Eq.~(\ref{eq:COM}) becomes
\begin{equation}
\sum_{n} \sum_{m=1}^{p}|\psi_{m}(n,t)|^2
= \sum_{m=1}^p \int_{-\pi}^{\pi} \frac{dk}{2\pi} \, |\phi_m(k,t)|^2
\label{eq:denom}
\end{equation}
For the numerator, the position operator in momentum space is \(i\partial_k\), so that
\begin{equation}
\sum_{n} \sum_{m=1}^p n \, |\psi_{m}(n,t)|^2
= \sum_{m=1}^p \int_{-\pi}^{\pi} \frac{dk}{2\pi} \,
\phi_m^*(k,t) \, i\frac{\partial}{\partial k} \phi_m(k,t).
\label{eq:numer}
\end{equation}

Since we focus on the short-time dynamics of the multiband case, we expand the exponential factor for small $t$. In the Appendix, it is shown that the  COM $n(t)$ is dominated by the second-order term, which characterizes the acceleration of the wave packet and can be expressed as 
\begin{equation}
n(t) \simeq \sum_{m=1}^p \sum_{s,s'} \int_{-\pi}^{\pi} \frac{i\,dk}{2\pi} 
\frac{\partial \big[ B_s^m(k) \big]{B_{s'}^m}^*(k) \, t^2}{\sum_{l=1}^p |C_l|^2} .
\label{eq:nfinal}
\end{equation}
with $B_s^m(k)=M_{s}^m(k) E_s(k)$. For a normalized initial state, the factor \(\sum_l |C_l|^2\)  equals unity.

To analyze the structure of the $n(t)$, we divide it to two parts to discuss. The first part is the intraband contribution,  defined as,
\begin{equation}
\label{eq-intraCMO}
n_{intra}(t) = \sum_{m=1}^p \sum_{s} \int_{-\pi}^{\pi} \frac{i\,dk}{2\pi} 
\frac{\partial \big[ B_s^m(k) \big] {B_s^m}^*(k) \, t^2}{\sum_{l=1}^p |C_l|^2}.
\end{equation}
Since the projection of the initial state onto each eigenstate is generally momentum dependent, the contribution of an individual band to the COM displacement is no longer determined solely by the area enclosed by its complex-energy spectrum \(E_s(k)\), but also depends on the momentum-dependent amplitude \(M_s^m(k)E_s(k)\). This provides one reason why the conventional single-band spectral-area relation generally breaks down in multiband systems.

In addition, the off-diagonal terms with \(s\neq s'\) give rise to interband interference contributions, which have no counterpart in single-band systems and further lead to the breakdown of the spectral-area relation. By pairing the contributions from $(s,s')$ and $(s',s)$, we obtain
\begin{align}
\label{eq-interCMO}
n_{inter}(t) = -\sum_{m=1}^p \sum_{s<s'} \int_{-\pi}^{\pi} \frac{\,dk}{\pi} 
\frac{\mathrm{Im}\qty[{B_{s'}^m}^*(k)\partial  \big[ B_s^m(k) \big]]}{\sum_{l=1}^p |C_l|^2} \, t^2.\,    
\end{align}
To elucidate the physical origin of these interband contributions, we first perform the summation over the sublattice index $m$, yielding,
\begin{align}
\label{eq-interCMO}
&n_{inter}(t) = - \sum_{s<s'} \int_{-\pi}^{\pi} \frac{dk}{\pi}
\frac{t^2}{\sum_{l=1}^p |C_l|^2}
 \operatorname{Im}\Big[
\beta_{s'}^* \left(\partial_k \beta_s\right)
   \nonumber\\ & \bra{u_{s^{\prime}}^R(k)}\ket{u_s^R(k)}
+\beta_{s'}^* \beta_s
\bra{u_{s^{\prime}}^R(k)}\partial_k\ket{u_s^R(k)}
\Big].
\end{align}
with $\beta_s = E_s(k)\sum_{l=1}^p C_{l} \, F_{s}^l(k)$.
Equation~\eqref{eq-interCMO} reveals two distinct contributions to the interband interference. The term contains $\bra{u_{s^{\prime}}^R(k)}\ket{u_s^R(k)}$ arises from the nonorthogonality of right eigenvectors associated with different bands, a characteristic feature of non-Hermitian systems~\cite{brody2014biorthogonal}. The second term,  involving 
$\bra{u_{s^{\prime}}^R(k)}\partial_k\ket{u_s^R(k)}$ is closely related to the Berry connection~\cite{bernevig2013topological} between different bands. Unlike the first contribution, this term can also be present in Hermitian systems. 

In the fully decoupled limit, the interband contribution vanishes. Specifically, a multiband system is fully decoupled if its Hamiltonian can be diagonalized by a $k$-independent unitary transformation $S$, such that
\begin{align}
    S^{\dagger}H(k)S=\operatorname{diag}\left(E_1(k), \ldots, E_p(k)\right).
\end{align}
The right eigenvector can be rewritten as $\ket{u_s^R(k)}=S e_s$, where $|e_s\rangle$ denotes the canonical basis vector. Consequently, the eigenvectors are mutually orthogonal and independent of momentum.  In this way, both the overlap and the Berry connection term vanish.  Meanwhile, the intraband contribution reduces to a weighted sum of the oriented areas enclosed by the individual complex-energy trajectories $E_s(k)$ under PBC.  Thus, the single-band spectral-area relation~\cite{longhi2022non} is recovered as a special case of the general multiband framework.

The above analysis reveals that self-acceleration in multiband lattices generally involves both intraband and interband contributions, thereby explaining why the conventional single-band spectral-area relation breaks down in multiband systems. While the band-resolved formulation provides insight into their distinct physical origins, evaluating these contributions separately requires detailed knowledge of the eigenenergies and eigenstates of all bands. Remarkably, the two contributions can be combined into a compact expression by exploiting the completeness relation of the eigenstates. Specifically, we have $\sum_s B_s^m(k)=[H(k)|\Phi_0\rangle]_m,$ which allows us to rewrite the COM displacement as
\begin{equation}
n(t)\simeq
\frac{it^2}{\sum_{l=1}^p|C_l|^2}
\int_{-\pi}^{\pi}\frac{dk}{2\pi}
\langle\Phi_0|
H^\dagger(k)\partial_kH(k)
|\Phi_0\rangle.
\label{eq-centralformula}
\end{equation}
This compact formulation incorporates both intraband and interband and serves as the central formula for our work. More importantly, it establishes a direct connection between the short-time acceleration, the Bloch Hamiltonian, and the initial excitation, providing a convenient framework for understanding and controlling self-acceleration in multiband non-Hermitian lattices.

\section{Tunable Self-Acceleration in Multiband Lattices} 
\begin{figure}
    \centering
    \includegraphics[width = 0.45 \textwidth]{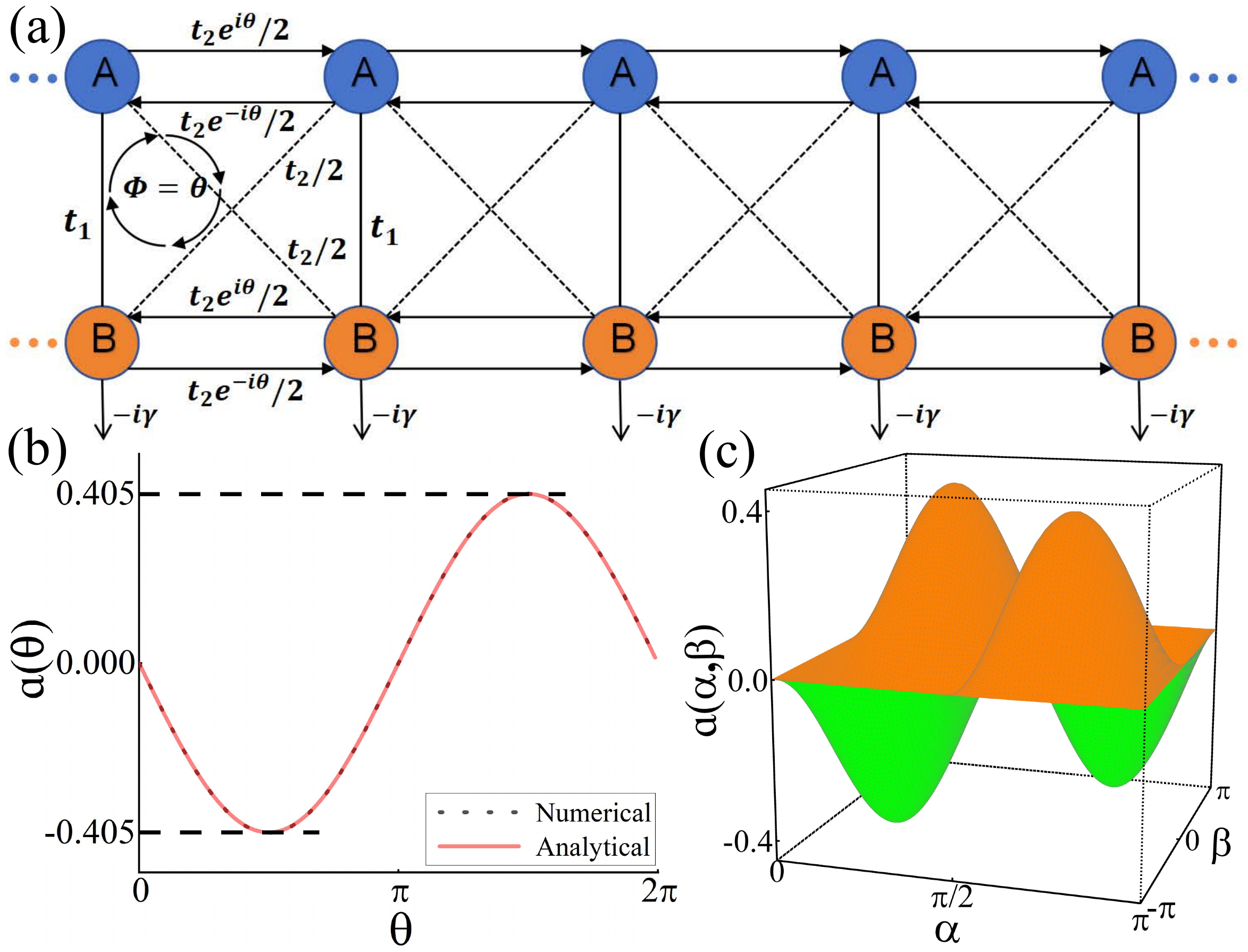}
    \caption{(a) Schematic illustration of the two-band lattice model consisting of sublattices \(A\) and \(B\). The black solid lines represent bidirectional intracell hoppings of amplitude \(t_1\) between the two sublattices. The black arrows indicate nearest-neighbor intrasublattice hoppings of amplitude \(t_2e^{\pm i\theta}/2\) along chain \(A\), with opposite Peierls phases along chain \(B\). The dashed lines denote intercell hoppings of amplitude \(t_2/2\) between sublattices \(A\) and \(B\). An onsite loss of strength \(\gamma\) is introduced on sublattice \(B\). (b) Initial acceleration $a(\theta)$ versus synthetic flux $\theta$. The red solid curve shows the analytical prediction from Eq.~(14), while the black dashed curve represents the numerical results obtained for a lattice of 201 unit cells at time \(t=1\). The parameters are  $t_1=0.6$, $t_2=0.45$, $\gamma=0.3$, $C_1=\sqrt{2}/2$, $C_2=-i\sqrt{2}/2$. \ (c) Initial acceleration $a(\alpha,\beta)$ as a function of the initial-state parameters $\alpha$ and $\beta$,with $C_1=\cos \alpha,C_2=e^{i \beta}\sin \alpha$. The surface is computed from the analytical formula Eq.~\eqref{eq-aana}. The other parameters are $t_1=0.6$, $t_2=0.45$, $\gamma=0.3$, $\theta=\pi/2$.}
    \label{fig-2}
\end{figure}

Having established the analytical formula for the multiband self-acceleration, we now demonstrate how the initial acceleration can be actively controlled. Two complementary tuning mechanisms are explored: the synthetic magnetic flux and the initial-state preparation in a two-band model in Fig.~\ref{fig-2}(a). As we shall see, both offer effective handles. 
 
To demonstrate these control mechanisms in a concrete setting, we consider a two-band lattice model consisting of sublattices (A) and (B), as illustrated in Fig.~\ref{fig-2}(a). The nearest-neighbor hoppings along the two sublattices have the same magnitude \(t_2/2\) but acquire opposite Peierls phases, generating a synthetic magnetic flux controlled by \(\theta\)~\cite{bernevig2013topological}. An onsite loss of strength \(\gamma\) is introduced on sublattice (B). Such flux-threaded non-Hermitian lattice models have been investigated in connection with various phenomena, including the NHSE and the edge-burst~\cite{wu2022flux,xue2022non}. The corresponding Bloch Hamiltonian is given by
\begin{equation}
H(k,\theta)=
    \begin{pmatrix}
        t_2\cos (k+\theta) & t_1+t_2 \cos k \\
        t_1+t_2 \cos k & -i\gamma +t_2cos(k-\theta)
    \end{pmatrix}
\end{equation}
where $\theta \in [0,2\pi]$ denotes the flux parameter. The non-Hermitian nature arises from the imaginary diagonal, while the flux $\theta$ provides an external knob to continuously modify the spectral geometry and, consequently, the self-acceleration. 

To verify our analytical formula for this flux-dependent model, we compute the initial acceleration in two independent ways. The analytical result is obtained directly from Eq.~\eqref{eq-centralformula}:
\begin{equation}\label{eq-aana}
    a_{ana}(\theta)=-\frac{4 t_2^2 \sin \theta \operatorname{Im}\left(C_1^* C_2\right)}{\left|C_1\right|^2+\left|C_2\right|^2} ,
\end{equation}
with the initial sttate being $\ket{\Phi_0}=(C_1,C_2)^T$ .
In contrast to the single-band case, where self-acceleration is primarily governed by nonreciprocal hopping~\cite{longhi2022non}, the initial acceleration in the present multiband system can be controlled through both the synthetic flux and initial-state preparation. 

Remarkably,  although the on-site loss $\gamma$ is the sole source of the non-Hermicity of the system and can give rise to the NHSE, the initial acceleration is independent of $\gamma$. This indicates that the short-time directional motion is governed by flux-induced interference between the sublattice components, rather than directly by the non-Hermitian loss. The NHSE, by contrast, can emerge from the combined effects of the synthetic gauge flux and dissipation~\cite{wu2022flux,xue2022non}. Notably,  even in the Hermitian limit $\gamma=0$ where the NHSE is absent, the presence of a synthetic gauge field can give rise to nonzero initial acceleration in multiband systems, in contrast to single-band Hermitian lattices, where the initial self-acceleration necessarily vanishes.

The numerical results are obtained by solving the time-dependent Schrödinger equation for the real-space Hamiltonian on a lattice consisting of 201 unit cells, with the wave packet evaluated at time \(t=1\). Fig.~\ref{fig-2}(b) presents the initial acceleration as a function of the flux parameter 
$\theta$. The two sets of results coincide perfectly across the entire range $\theta \in[0,2 \pi]$, providing strong validation of our analytical formula. Notably, the acceleration exhibits a periodic modulation with $\theta$, with its magnitude and sign tunable by the flux. At specific values of $\theta$, the acceleration vanishes entirely, indicating a complete suppression of the self-acceleration. 

The analytical formula also predicts a strong dependence of the self-acceleration on the initial state, specifically on the amplitudes $C_1$ and $C_2$ initially populating the two sublattices. To visualize this dependence, we set the flux to a fixed value $\theta =\pi/2$, which simplifies the Hamiltonian to
\begin{equation}
H(k)=
    \begin{pmatrix}
        -t_2\sin k & t_1+t_2 \cos k \\
        t_1+t_2 \cos k & -i\gamma+ t_2\sin k
    \end{pmatrix} .
\end{equation}

We parametrize the initial state as $C_1=\cos \alpha$ and $C_2=e^{i \beta}\sin \alpha$, with $\alpha \in [0,\pi]$ and $\beta \in[-\pi,\pi]$. This parameterization covers all possible normalized superpositions of the two sublattice excitations, with $\alpha$ controlling the relative weight between the two sublattices and $\beta$ governing their relative phase.  Substituting this parametrization into Eq.~\eqref{eq-aana}, we obtain
\begin{align}
    a(\alpha,\beta)
=-2t_2^2\sin(2\alpha)\sin\beta.
\end{align}
The resulting dependence is illustrated in Fig.~\ref{fig-2}(c). The acceleration vanishes when the excitation is confined to a single sublattice or when the relative phase $\beta$ is \(0\) or \(\pi\). In contrast, equal-amplitude superpositions with relative phases \(\beta=\pm\pi/2\) produce accelerations of opposite signs and maximal magnitude. Thus, even for a fixed Hamiltonian, the direction and magnitude of the initial acceleration can be controlled solely through initial-state preparation.

Taken together, these results demonstrate that the self-acceleration in multiband systems can be controlled by both the synthetic magnetic flux and the choice of initial state, and cannot, in general, be determined solely from the area of energy spectrum.

\section{Conclusions and discussions.}
In this work, we have investigated self-acceleration in multiband non-Hermitian lattices and derived a general analytical expression for the short-time acceleration of localized wave packets. We have shown that the short-time acceleration can be decomposed into intraband and interband contributions and, unlike in single-band systems, cannot generally be determined solely from the areas enclosed by the complex-energy 1bands. Remarkably, the initial acceleration can remain nonzero even in the absence of the NHSE, owing to the the existence of the synthetic gauge field. This behavior contrasts with the conventional single-band picture, in which the absence of the NHSE implies vanishing initial self-acceleration. In the fully decoupled limit, the interband contribution vanishes, while the intraband response reduces to a weighted sum of the individual single-band spectral-area contributions, recovering the conventional single-band relation.

Furthermore, we have demonstrated that the short-time acceleration can be flexibly controlled through both the synthetic gauge flux and initial-state preparation in a two-band model. This provides an additional mechanism for controlling short-time wave-packet dynamics beyond the nonreciprocal-hopping mechanism in single-band systems. Our results deepen the understanding of the interplay between synthetic gauge fields and non-Hermitian dynamics~\cite{lin2025manipulating,wu2022flux}, and suggest potential avenues for manipulating directional transport in multiband lattices~\cite{xue2021simple,wanjura2020topological,porras2019topological}.

This work is supported by the
Natural Science Foundation of Hunan Province ((Grant No. 2024JJ6011).

\begin{widetext}
\appendix*
\section{Derivation of the short-time center-of-mass displacement}

Substituting the explicit expression for \(\phi_m(k,t)\) into the numerator of the center-of-mass (COM) displacement and evaluating the momentum derivative, we obtain

\begin{equation}
\sum_{n}\sum_{m=1}^{p}n|\psi_n^m(t)|^2
=
\sum_{m=1}^{p}\sum_{s,s'}
\int_{-\pi}^{\pi}\frac{i\,dk}{2\pi}
\left[
\frac{\partial M_s^m(k)}{\partial k}
-iM_s^m(k)\frac{\partial E_s(k)}{\partial k}t
\right]
M_{s'}^{m*}(k)
e^{i[E_{s'}^*(k)-E_s(k)]t}.
\label{eq:numer2}
\end{equation}
Since we focus on the short-time dynamics of multiband systems, we expand the exponential factor in Eq.~\eqref{eq:numer2} in powers of \(t\),

\begin{equation}
\begin{aligned}
e^{i(E_{s'}^*-E_s)t}
=1+i(E_{s'}^*-E_s)t-\frac{1}{2}(E_{s'}^*-E_s)^2t^2
+\mathcal O(t^3).
\end{aligned}
\end{equation}
We first consider the zeroth-order contribution to the numerator of the COM displacement, which reads

\begin{equation}
\begin{aligned}
N^{(0)}
=\sum_{m=1}^{p}\sum_{s,s'}
\int_{-\pi}^{\pi}\frac{i\,dk}{2\pi}
\frac{\partial M_s^m(k)}{\partial k}
M_{s'}^{m*}(k)
=\sum_{m=1}^{p}
\int_{-\pi}^{\pi}\frac{i\,dk}{2\pi}
\frac{\partial}{\partial k}
\left[\sum_s M_s^m(k)\right]
\left[\sum_{s'}M_{s'}^m(k)\right]^*
=0,
\end{aligned}
\end{equation}
where we have used the completeness relation \(\sum_s M_s^m(k)=C_m\) and the momentum independence of the initial excitation \(C_m\). This result is consistent with the initial wave packet being localized at the origin.

The first-order contribution is given by

\begin{equation}
N^{(1)}
=-\sum_{m=1}^{p}\sum_{s,s'}
\int_{-\pi}^{\pi}\frac{dk}{2\pi}
M_{s'}^{m*}
\left[
\frac{\partial M_s^m}{\partial k}
(E_{s'}^*-E_s)
-M_s^m\frac{\partial E_s}{\partial k}
\right]
=\sum_{m=1}^{p}
\int_{-\pi}^{\pi}\frac{dk}{2\pi}
C_m^*
\frac{\partial}{\partial k}
\left[\sum_s M_s^m(k)E_s(k)\right]
=0.
\end{equation}
Here, the last equality follows from the periodicity of the Bloch Hamiltonian, which ensures that the momentum integral of the total derivative vanishes. Therefore, the initial velocity of the wave packet is zero.

Since both the zeroth- and first-order contributions vanish, the leading contribution to the numerator arises at second order in time:

\begin{align}
N^{(2)}
=
\sum_{m=1}^{p}\sum_{s,s'}
\int_{-\pi}^{\pi}\frac{i\,dk}{2\pi}
\bigg[
-\frac{1}{2}
M_{s'}^{m*}(k)
\frac{\partial M_s^m(k)}{\partial k}
\left(E_{s'}^*(k)-E_s(k)\right)^2
+M_s^m(k)
\frac{\partial E_s(k)}{\partial k}
M_{s'}^{m*}(k)
\left(E_{s'}^*(k)-E_s(k)\right)
\bigg].
\end{align}
Using the completeness relation and integrating the total-derivative terms by parts, the above expression can be simplified to
\begin{equation}
N^{(2)}t^2
=
\sum_{m=1}^{p}\sum_{s,s'}
\int_{-\pi}^{\pi}\frac{i\,dk}{2\pi}
\frac{\partial\left[B_s^m(k)\right]}{\partial k}
{B_{s'}^m}^*(k)t^2,
\end{equation}
with $B_s^m(k)=M_{s}^m(k) E_s(k)$. This second-order contribution characterizes the initial acceleration of the wave packet.

We next consider the normalization factor in the COM displacement. In the short-time limit, its leading-order contribution reduces to the norm of the initial excitation, as follows from Eq.~\eqref{eq:denom}:

\begin{equation}
\begin{aligned}
D(t)=\sum_{m=1}^{p}
\int_{-\pi}^{\pi}\frac{dk}{2\pi}
\sum_{s,s'}
M_s^m(k)M_{s'}^{m*}(k)
+\mathcal O(t)=\sum_{m=1}^{p}|C_m|^2+\mathcal O(t).
\end{aligned}
\end{equation}
Since the numerator starts at order \(t^2\), the higher-order corrections to the normalization factor do not affect the leading-order COM displacement.  

Combining the above results, we finally obtain the short-time expansion

\begin{equation}
n(t) = \sum_{m=1}^p \sum_{s,s'} \int_{-\pi}^{\pi} \frac{i\,dk}{2\pi} 
\frac{\partial \big[ B_s^m(k) \big]{B_{s'}^m}^*(k) \, t^2}{\sum_{l=1}^p |C_l|^2}
+\mathcal O(t^3).
\end{equation}
Thus, the leading-order COM displacement is quadratic in time, and its coefficient determines the initial self-acceleration of the wave packet.

\end{widetext}
\bibliography{manuscript.bib}

\end{document}